**UMZEIT II**

# The REM Attention Reset

*How phasic REM sleep resynchronizes cerebellar timing to restore temporal continuity and attention*

*“Sleep is to a man what winding up is to a clock.” Arthur Schopenhauer.*

*Running title: The REM attention reset*

Jamshid Ghajar, MD, PhD, FACS · Brain Trauma Foundation

Brain Trauma Foundation, 1300 El Camino Real, Suite 100 Menlo Park, CA 94025
Correspondence: jam@umzeit.com ORCID: 0009-0000-8927-6545

Umzeit series — how the brain adapts to biological time in pursuit of temporal continuity: Evolution, Sleep, Consciousness and Disorders: an evidence-based hypothesis

## Abstract

It is postulated that phasic rapid eye movement (REM) sleep recalibrates the timing of a closed visual sensorimotor loop, and that this nightly recalibration restores the precision of attention and also produces dream content. The Reset circuit runs from the superior colliculus through pontine relays, including the nucleus reticularis tegmenti pontis, to cerebellar granule cells and Purkinje cells in oculomotor territories, and from the deep cerebellar nuclei back to the superior colliculus. Output of the loop, together with ponto-geniculo-occipital (PGO) activity, also drives a Dream circuit that passes through the thalamus to cortex and produces visual dreaming.

During phasic REM, collicular and PGO activity is proposed to supply a coherent mossy-fiber reference signal while climbing-fiber teaching signals fall silent. Coherent drive without error-driven perturbation allows the granule-cell population to resynchronize, in the manner of coupled oscillators, without overwriting learned timing relationships. Synchronous Purkinje output then drives time-locked deep-nuclear spiking.

The hypothesis answers a question left open by the predictive brain state framework: whether sleep restores accurate cerebellar timing. Sleep deprivation increases visual tracking variability, and timing variability and REM sleep follow inverse trajectories across the lifespan. Cortical alpha activity and cortical visual activation are treated as downstream readouts of the recalibrated loop rather than as its mechanism. The hypothesis is distinguished from memory-consolidation and defensive-activation theories of REM sleep, and testable questions are set out at the molecular, circuit, behavioral, developmental, comparative and clinical levels.

In 2009, Ghajar and Ivry asked whether rest or sleep restores accurate cerebellar timing and, if so, what specific role REM sleep might play (Ghajar and Ivry, 2009). The question arose from the predictive brain state framework, in which attention reduces performance variability by generating moment-to-moment sensory expectancies that are synchronized with incoming input. The framework assigned this function to a coupled prefrontal–parietal–cerebellar network: prefrontal and inferior parietal cortex maintain anticipatory spatial activity, while the cerebellum supplies the precisely timed delays that align expectancy with sensory input. Its failure is expressed behaviorally as increased intra-individual variability, a signature seen in fatigue, aging, early development, traumatic brain injury and other disorders of attention, and measured most directly in predictive visual tracking.

Umzeit I (Ghajar, 2026) proposed that this predictive timing is the organizing computation of nervous-system evolution and that the cerebellar granule-cell layer is its scaffold. An analog scaffold that sets timing must itself drift with use. What restores it? It is postulated here that the restoring operation is phasic REM sleep, and that its target is a closed visual sensorimotor loop: superior colliculus to pontine nuclei and the nucleus reticularis tegmenti pontis (NRTP), to cerebellar cortex and deep nuclei, and back to the superior colliculus. The purpose of the loop is accurate temporal prediction for visual interaction. Its recalibration should be evident as restored precision and reduced variability in visual tracking, and as temporal continuity in dream content. The development, peak and decline of attention across the lifespan are mirrored in both visual sensorimotor variability and nightly REM density.

What is being recalibrated, however, depends on what REM sleep is taken to be. Its components (rapid eye movements, muscle twitches, cortical activation, atonia) appear, disappear and recombine across development and across species, so that a single template drawn from adult mammals fits poorly (Blumberg et al., 2020). The many names given to the state, from active and paradoxical sleep to desynchronized, rhombencephalic and dream sleep, record attempts to capture its essential feature. REM sleep is also not uniform within a night. Phasic REM, marked by bursts of eye movements and PGO-related activity, and tonic REM, without them, are distinct neural states in their spontaneous and evoked cortical activity; environmental alertness is largely reduced during phasic REM and partly reinstated during tonic REM, and the alternation of the two may support both sleep regulation and information processing (Simor et al., 2020). The present hypothesis is therefore stated for one microstate and one circuit. Its claim is not that REM sleep in general serves timing, but that phasic REM recalibrates the timing of a specific visual sensorimotor loop.

## The Superior Colliculus as a Sensorimotor Hub

The superior colliculus is the proposed entry point and return target of the circuit. It is an evolutionarily conserved structure for detecting, localizing and orienting toward salient visual events, with central roles in visuospatial attention, saccade generation and perceptual decision-making (Krauzlis et al., 2013; Basso and May, 2017; Benarroch, 2023). It integrates inputs from nearly the entire neuraxis: excitatory cortical input from the frontal eye field and intraparietal sulcus, core nodes of the dorsal attention network; auditory input from the inferior colliculus; and somatosensory input from the spinal cord. Together these form multisensory units that respond most strongly to stimuli that coincide in space and time (Benarroch, 2023).

Five properties make the colliculus relevant to a timing scaffold of about 100 ms. First, its sensory and motor maps are topographically aligned, with the retinal map serving as a template that keeps every input in register with motor commands (Benarroch, 2023). Second, it predicts saccade timing precisely: collicular burst neurons discharge 20–100 ms before saccade onset with a precision of 2–3 ms (Sparks, 1999), providing an exact temporal reference. Third, it sends corollary discharge to cortex. Through the mediodorsal thalamus to the frontal eye field, it conveys advance information about each impending eye movement (Sommer and Wurtz, 2004, 2008). Fourth, it sends error signals to the cerebellum: subthreshold collicular stimulation after a saccade induces adaptation indistinguishable from visually induced adaptation (Soetedjo et al., 2009), so the collicular route to the cerebellum carries timing-error information. Fifth, through the NRTP it supplies mossy-fiber input that calibrates oculomotor timing (Thier and Möck, 2006).

The colliculus is also active during REM sleep (Benarroch, 2023), and pharmacological modulation of its cholinergic, GABAergic and glutamatergic components alters REM sleep expression (Mishra and Mallick, 2023). REM-related collicular activity is therefore positioned to provide internally generated visual-oculomotor timing input to the cerebellum when the external visual world is absent.

## A Closed Tecto-Ponto-Cerebello-Tectal Loop

The core of the hypothesis is a re-entrant collicular–cerebellar loop specialized for visual sensorimotor timing (Figure 1). It has three limbs.

The first is the mossy-fiber limb, from colliculus through pontine nuclei and NRTP to cerebellar cortex. The colliculus projects topographically to the basilar pontine nuclei and the NRTP (Burne et al., 1981). Pontine neurons that receive collicular input respond to moving visual stimuli and relay this information to the posterior vermis and other oculomotor territories of the cerebellum (Mower et al., 1980; Matsuzaki and Kyuhou, 1997; Thier and Möck, 2006). This is proposed to be the coherent reference pathway during phasic REM.

The second is the climbing-fiber limb, from colliculus through the inferior olive to cerebellar cortex. The deep collicular layers project to the contralateral inferior olive, including medial accessory olive territories that send climbing fibers to the oculomotor vermis (Kyuhou and Matsuzaki, 1991; May et al., 2024). During waking this pathway carries visual error information for adaptation. During phasic REM, the model predicts that complex-spike error signaling is reduced, shifting the circuit from online teaching toward timing recalibration.

The third is the return limb, from the deep cerebellar nuclei to the colliculus. Fastigial, interposed and dentate nuclei project back to the intermediate and deep collicular layers, closing the loop (Roldán and Reinoso-Suárez, 1981; Hirai et al., 1982; Kawamura et al., 1982; Gayer and Faull, 1988). The return projection is critical: the cerebellum is not merely a downstream recipient of collicular signals but a recurrent timing partner that can update collicular orienting commands.

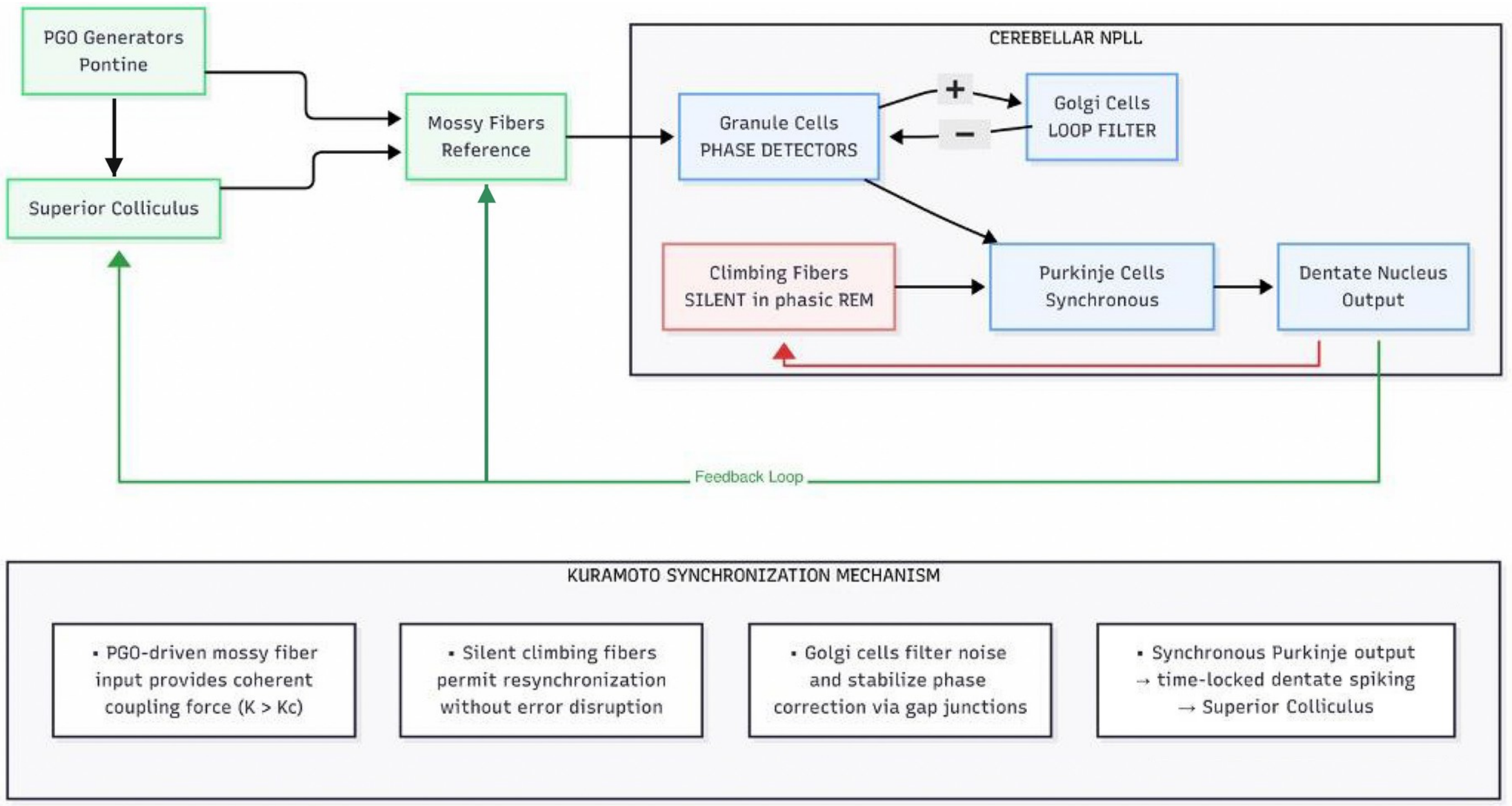

**Figure 1.** Closed tecto-ponto-cerebello-tectal circuit proposed for phasic REM calibration of visual temporal prediction. PGO generators and the superior colliculus provide coherent mossy-fiber reference input through pontine relays to cerebellar granule cells. Granule cells act as phase detectors, Golgi cells provide loop filtering, and reduced climbing-fiber (complex-spike) activity limits error-driven perturbation. Synchronous Purkinje output drives time-locked dentate and deep-nuclear spiking, which returns to the superior colliculus through cerebellotectal projections. The lower panel summarizes the proposed Kuramoto-like synchronization mechanism.

This architecture recasts phasic REM as a state-dependent mode of the same circuit used in waking. During waking, the loop supports visually guided action through both mossy-fiber context signals and climbing-fiber error signals. During phasic REM, internally generated collicular and PGO-related activity is proposed to drive the mossy-fiber limb while reduced complex-spike activity limits error-driven perturbation. The result is a closed-loop rehearsal and calibration state in which visual timing commands circulate from colliculus to pontine relays, granule-cell and Purkinje networks, deep nuclei and back to colliculus, improving the precision of temporal prediction for the next day’s visual behavior.

The hypothesis is therefore strongest in the visual and oculomotor domain. Its most direct behavioral predictions concern smooth pursuit, saccade adaptation, trans-saccadic stability, flash-lag and apparent-motion timing, and the variability of continuous visual tracking. Broader effects on attention, readiness and cognitive continuity are treated as downstream consequences of improved visual sensorimotor prediction rather than as the primary mechanism.

## Granule Cells as a Timing Scaffold

Within this framework, cerebellar granule cells are the high-dimensional substrate through which collicular and pontine visual-oculomotor reference signals are transformed into precisely timed cerebellar output. They are not claimed to be a free-standing global clock; they are the cerebellar component of a closed visual prediction loop that returns calibrated timing to the superior colliculus and, secondarily, to thalamo-cortical networks.

Granule cells make up the large majority of neurons in the brain, outnumbering all other neurons combined (Herculano-Houzel, 2010). Across mammals, neurons are added to the cerebral cortex and cerebellum in concert, at roughly two cortical and eight cerebellar neurons for every neuron added to the rest of the brain (Herculano-Houzel, 2011; Herculano-Houzel et al., 2014). Brain scaling in evolution is thus not an increasing dominance of the cortex but a coordinated addition of cortical and cerebellar neurons. Their scale and divergent–convergent connectivity make granule cells a plausible substrate for high-dimensional representations of temporal context across sensorimotor tasks. They also encode more than immediate sensorimotor context: in vivo, granule cells represent expectation and reward prediction on subsecond timescales (Wagner et al., 2017), consistent with a role in predictive temporal coding.

## Why Must the Climbing Fibers Fall Silent?

During REM sleep, complex-spike activity in Purkinje cells is reduced while simple-spike activity rises (Mano, 1970; Hobson and McCarley, 1972). In cats, mossy-fiber activity is higher during the rapid eye movements of REM sleep than in non-REM sleep, whereas climbing-fiber activity is reduced phasically and increases only when eye movements are absent (Marchesi and Strata, 1971). The preponderance of mossy-fiber over climbing-fiber drive in REM sleep has led to the suggestion that the sleeping cerebellum is engaged in internal processing and consolidation rather than in processing external sensory events (Rodríguez-Labrada and Velázquez-Pérez, 2026).

In the present model this dissociation is essential. During waking, climbing-fiber error signals drive adaptive visuomotor learning through plasticity at the parallel-fiber–Purkinje synapse (Ito, 2001, 2006). Comparative evidence places this error signal at the origin of the cerebellum itself: the inferior olive is what distinguishes the cerebellum from cerebellum-like sensory filters, and its climbing-fiber error signal is what enabled cerebellar calibration of movement (Dean and Anderson, 2026). During recalibration, however, the same error signals would oppose coherent coupling. Phasic REM therefore creates a protected calibration window in which collicular timing signals are active but error-driven teaching is minimized.

With complex spikes reduced, Purkinje-cell simple spikes are expected to be driven predominantly by parallel-fiber input, and coherent granule-cell activity should increase the temporal alignment of Purkinje output. Deep-nuclear output should then transmit timing most effectively, because the cerebellar nuclei respond best to synchronized Purkinje input. In the closed loop, this output returns to the colliculus through cerebellotectal projections and also appears as a thalamo-cortical timing readout.

## Granule, Purkinje and Deep-Nuclear Activity During Sleep

The physiology most relevant to the loop is the dissociation between mossy-fiber and parallel-fiber drive on one hand and climbing-fiber teaching signals on the other. Granule-cell calcium activity increases during REM sleep after motor training, and REM sleep contributes to the formation of new parallel-fiber varicosities (Chen and Li, 2023). Purkinje-cell simple-spike activity is highest during REM sleep, whereas complex-spike activity is lowest (Mano, 1970). This pattern fits a mossy-fiber-driven calibration state rather than an error-teaching state.

Deep-nuclear activity is also modulated by state. Interpositus and fastigial unit activity increases during REM sleep (Palmer, 1979), and lesions of the superior cerebellar peduncle in cats shorten REM episodes, implicating cerebellar output pathways in REM architecture (de Andrés and Reinoso-Suárez, 1979; Canto et al., 2017). During waking temporal prediction, Purkinje cells and deep-nuclear neurons carry distinct predictive signals (Okada et al., 2025), and excitatory nucleocortical projections from the cerebellar nuclei back to the granular layer provide internal amplification (Gao et al., 2016), a recurrent route by which deep-nuclear output can feed back onto the timing scaffold.

Increased granule-cell activation in REM sleep is not a nonspecific rise in all precerebellar input. Neurons of the lateral reticular nucleus, another major precerebellar relay, are suppressed during REM sleep (Stettner et al., 2013), which suggests that REM drive is biased toward REM-active pontine and visual-oculomotor pathways. The crucial prediction, then, is not simply that the cerebellum is active in REM sleep but that its activity is organized along the collicular–pontine–cerebellar–collicular loop: phasic REM should show increased coherence among collicular activity, pontine mossy-fiber input, granule-cell and Purkinje synchrony, and deep-nuclear output returning to the colliculus.

Because phasic and tonic REM are distinct microstates, the key missing experiment is state-resolved loop physiology. Intracranial recordings show that phasic REM has spectral and connectivity patterns distinct from tonic REM (Simor et al., 2019, 2020; Avigdor et al., 2025). The decisive experiment would record colliculus, pontine relays, cerebellar cortex, deep nuclei, and thalamic and cortical readouts across phasic and tonic REM.

## Does Dentate Output Increase During Phasic REM?

The hypothesis requires that dentate output increase during phasic REM, and converging evidence supports a mechanism for it (Figure 2). First, climbing-fiber activity is minimal during REM sleep: complex-spike activity is lower than in both waking and slow-wave sleep (Mano, 1970; Hobson and McCarley, 1972). Second, reduced climbing-fiber input releases Purkinje simple-spike firing: blocking climbing-fiber input produces a large increase in Purkinje firing rate, whereas increasing climbing-fiber activity suppresses it (Zucca et al., 2016). Third, synchronized Purkinje activity drives time-locked spiking in the cerebellar nuclei (Person and Raman, 2012), and the synchrony of inhibition facilitates mossy-fiber-driven nuclear spiking (Wu and Raman, 2017). Fourth, dentate neurons are activated by release from Purkinje inhibition rather than by rebound excitation (Ishikawa et al., 2014).

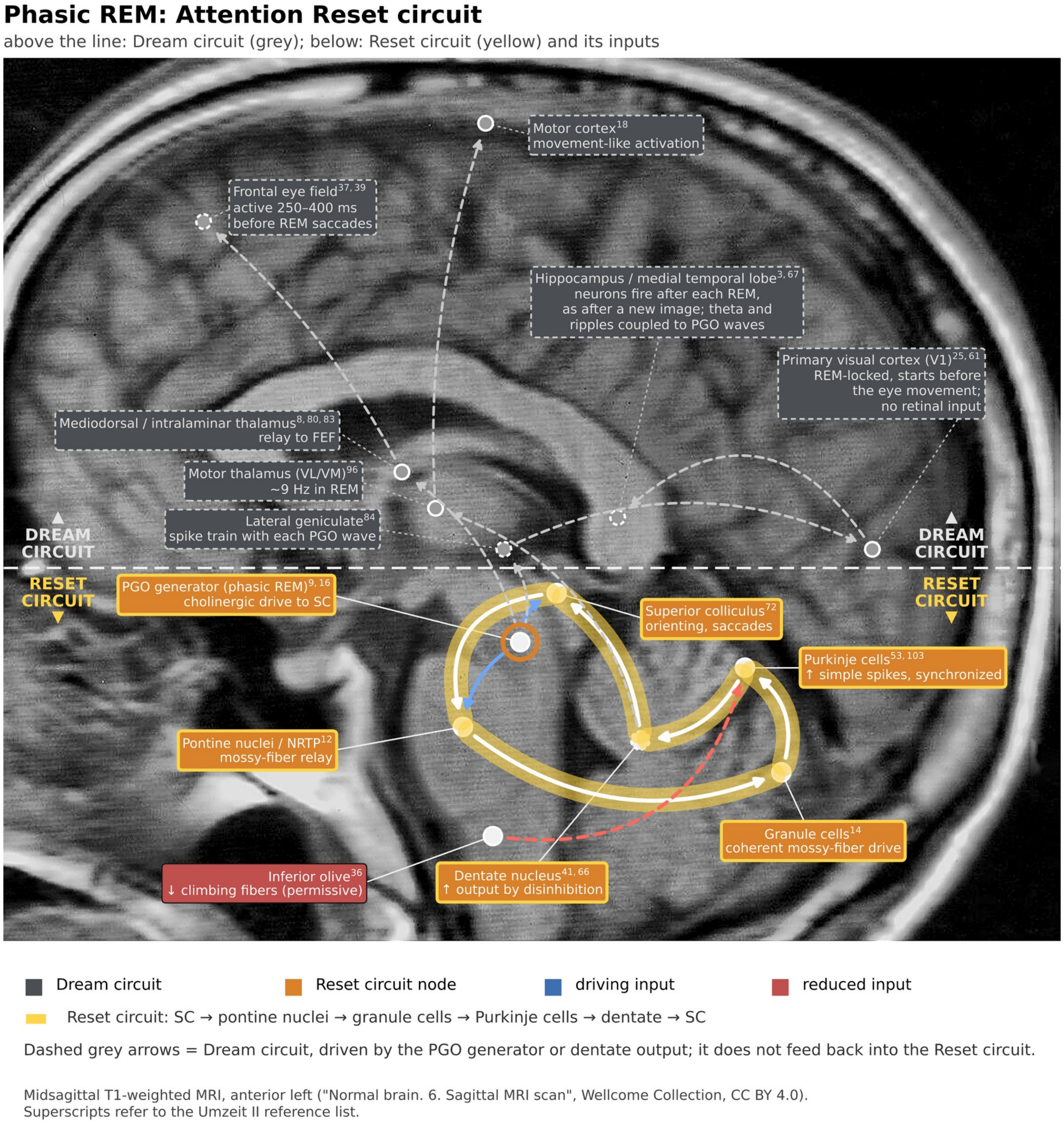

**Figure 2.** The proposed phasic-REM Reset circuit and Dream circuit, drawn on a midsagittal MRI. A horizontal line separates two circuits. Below it, the Reset circuit (yellow band; orange boxes) is the closed tecto-ponto-cerebello-tectal loop, driven by the PGO generator (orange ring; driving input in blue) while climbing-fiber input from the inferior olive is reduced (red). Above it, the Dream circuit (grey boxes, dashed arrows) comprises the frontal eye field, the motor thalamus and motor cortex, the lateral geniculate, V1 and the hippocampus; it is driven by the PGO generator or by dentate output and does not feed back into the Reset circuit. In human medial temporal lobe, including hippocampus, neurons are suppressed just before each REM in sleep and fire transiently afterwards, as they do after a newly presented image in waking (Andrillon et al., 2015). In macaques, pontine PGO waves are coupled to hippocampal theta and sharp-wave ripples (Ramirez-Villegas et al., 2021). Visual input reaches the hippocampus from visual cortex through occipitotemporal and parahippocampal cortex. During phasic REM the pontine PGO generator (peribrachial area and cholinergic PPT/LDT; Datta, 1997) projects to the superior colliculus (Beninato and Spencer, 1986) and, through the mediodorsal and intralaminar thalamus (Benarroch, 2013; Stanton et al., 1988; Sommer and Wurtz, 2004), to the frontal eye field, whose activity tracks REM saccades (Hong et al., 1995) and precedes them by 250–400 ms (Ioannides et al., 2004). With no retinal input and climbing-fiber error signals from the inferior olive reduced (red, dashed), pontine mossy-fiber input synchronizes Purkinje simple spikes and the dentate nucleus is released from inhibition. The PGO generator also drives the lateral geniculate nucleus (Steriade et al., 1989) and primary visual cortex, where activity locked to REMs begins before the eye movement without retinal input (Miyauchi et al., 2009) and appears in human V1 as sharply contoured theta waves in phasic REM (Frauscher et al., 2018). Dentate output returns to the superior colliculus, which projects back to the pontine nuclei to close the tecto-ponto-cerebello-tectal Reset circuit (yellow

band), and reaches motor cortex through the motor thalamus (VL/VM). Dashed rims mark lateral structures projected onto the midsagittal plane; the bar-ended line marks inhibition. Superscripts refer to the reference list. MRI: Wellcome Collection, CC BY 4.0.

The dentate nucleus projects both to the superior colliculus, completing the loop, and to the motor thalamus (VL/VM), reaching motor cortex. Both targets show increased activity during phasic REM.

## Partial Resynchronization: The Kuramoto Model

The central computational problem is how to restore coherence without erasing learned timing relationships. Resetting every oscillator to the same phase would destroy useful relative timing. The required operation is partial resynchronization: reducing drift-induced phase dispersion while preserving task-relevant timing structure.

The Kuramoto model provides a framework for this operation (Kuramoto, 1984). A large population of independent oscillators can synchronize spontaneously when coupling exceeds a critical threshold, without requiring every oscillator to share the same phase. The model describes $N$ coupled oscillators, each with natural frequency $\omega_i$ and phase $\theta_i$:

$$d\theta_i/dt = \omega_i + (K/N) \, \Sigma_j \sin(\theta_j - \theta_i)$$

where $K$ is the coupling strength. When $K$ exceeds a critical value $K_c$, the population passes from incoherence to partial or complete synchronization (Acebrón et al., 2005). Synchrony is measured by the order parameter

$$r = (1/N) \, |\Sigma_j e^{i\theta_j}|$$

which is 0 for complete desynchronization and 1 for perfect synchronization. Intermediate values describe partial synchronization, which is what is needed to maintain learned timing relationships while restoring overall coherence. For a Lorentzian distribution of natural frequencies of width $\Delta$, the critical coupling is $K_c = 2\Delta$; below it the oscillators remain desynchronized, and above it a growing fraction synchronizes.

It is proposed that the granule-cell population can be modeled, at an appropriate level of abstraction, as a large oscillator ensemble embedded in the collicular–pontine–cerebellar–collicular loop. The relevant variable is not isolated cellular periodicity but the timing relationship between incoming visual-oculomotor reference signals and the cerebellar output that returns to the colliculus. During phasic REM, effective coupling should increase for three reasons: collicular and PGO-related input provides a coherent mossy-fiber reference, complex-spike perturbation is reduced, and Golgi-cell inhibition filters population activity, regulating granule-cell synchrony as different forms of inhibition do in models of the granular layer (Tang et al., 2021). This state should enhance loop coherence without overwriting waking visuomotor learning, allowing the population to resynchronize during REM while keeping task-specific timing relationships for waking.

What supplies coupling strong enough to cross threshold? PGO waves arise in the pons (Datta, 1997), occur in phasic clusters, drive lateral geniculate and perigeniculate thalamic neurons (Steriade et al., 1989), and have been recorded as PGO-like waves in the human subthalamic region during REM sleep (Fernández-Mendoza et al., 2009). Their rhythmic, high-amplitude structure is proposed to provide coupling above the critical threshold for partial synchronization (Gott et al., 2017). The progressive lengthening of REM periods across the night may then allow synchronization to accumulate over successive cycles. This is a prediction rather than a demonstrated fact: later phasic REM episodes should show stronger or more complete collicular–cerebellar coherence than earlier ones.

## A Neuronal Phase-Locked Loop

A phase-locked loop synchronizes an internal oscillator to an external reference through three operations: phase detection, loop filtering and oscillator adjustment. The proposed neuronal phase-locked loop maps these operations onto the cerebellar microcircuit (Figure 1). Granule cells act as phase detectors: they receive mossy-fiber input carrying visual, oculomotor and REM-related reference signals from pontine relays driven in part by the colliculus, and their instantaneous firing probability reflects the relationship between reference timing and local excitability. Golgi-cell feedback provides loop filtering and oscillator control: Golgi inhibition regulates granule-cell excitability, and this negative feedback offers a mechanism by which coherent collicular and PGO-related input can reduce timing dispersion across the population.

A key prediction is that cerebellar activation precedes cortical visual activation. PGO-like waves in the deep cerebellar nuclei have been reported to precede occipital cortical waves by about 20 ms (reviewed in Canto et al., 2017), consistent with cerebellar loop output helping to organize later cortical visual timing rather than merely following it. The REM saccade and its corollary discharge are routed through the same collicular architecture used for waking orienting. In phasic REM, these internally generated commands can drive pontine mossy-fiber input without external visual stimulation, providing a clean timing reference for recalibrating the loop.

## Thalamic and Cortical Readouts

The dentate and interposed nuclei converge on the motor thalamus (VL/VM), which projects to motor and premotor cortex (Rispal-Padel et al., 1987). In the framework this pathway is a readout of cerebellar timing output, secondary to the collicular–cerebellar loop proposed to recalibrate visual prediction. In mice, ventromedial (VM) motor thalamic neurons fire at about 9 Hz during REM sleep, close to their waking rate of about 10 Hz and more than twice their non-REM rate (Wang et al., 2022). This near-waking rate is notable because it falls in the alpha range associated with perceptual sampling at about 100 ms. It is proposed that motor thalamic firing and cortical alpha dynamics index the operating frequency of the recalibrated visual timing system. Sleep may therefore restore alpha-band temporal organization partly through cerebellar and collicular–cerebellar recalibration rather than through local cortical mechanisms alone. This remains a prediction: concurrent collicular, cerebellar, thalamic and cortical recordings should show that restored cortical timing follows improved loop coherence.

Motor cortex is engaged as well. Intracerebral recordings show that phasic REM, but not tonic REM or non-REM sleep, can activate motor cortex with patterns resembling voluntary movement, including mu-rhythm desynchronization and increased gamma activity (De Carli et al., 2016). This activation occurs while spinal motor output is suppressed. Under the REM Reset model it is not paradoxical: motor timing circuitry is run at operating frequency while final movement is blocked, and dream movement may reflect a timing-and-action system undergoing recalibration.

## First-Person Spatial Dreaming with Temporal Continuity Offline

The REM dream resembles a recalled experience with the first-person viewpoint and spatial layout of a remembered scene, but lacking the precise interactive timing that produces temporal continuity in waking life. While the Reset circuit resynchronizes the granule-cell timing scaffold during phasic REM, temporal sensorimotor synchronization is offline. Dreams are therefore predominantly egocentric and spatial: the dreamer is placed at a location among objects and people but does not engage them in the timed sensorimotor interaction of daily life, as when a tennis match is watched with saccades while the ball is not tracked and no stroke is timed.

Dream phenomenology fits this profile. REM dreams are lived by an embodied dream self that usually resembles the waking self (Occhionero and Cicogna, 2011); the dream self is absent or an uninvolved observer in only a minority of reports, 13.1% in one analysis (Lipnicki, 2026). Compared with waking reports, dream reports are dominated by visual and spatial detail and carry less awareness of the passage of time and less sense of agency (Elce et al., 2026). The first-person viewpoint is preserved even though the parietal cortex that anchors self-location in waking (Ionta et al., 2011) is deactivated in REM sleep, together with precuneus and dorsolateral prefrontal cortex (Maquet et al., 1996). REM activations fall instead in a network that includes retrosplenial, parahippocampal and extrastriate visual cortex (Uitermarkt et al., 2020), consistent with a viewpoint carried by scene-processing regions.

The cortex that would supply timed motion appears not to be engaged. REM-locked activity has been imaged in the pontine tegmentum, thalamus and primary visual cortex and in a wider network that includes the thalamic reticular nucleus, claustrum, retrosplenial cortex and the oculomotor circuit (Miyauchi et al., 2009; Hong et al., 2009), but activation of the medial superior temporal area (MST) has not been reported. MST integrates complex motion with vestibular and eye-movement signals, belongs to the smooth-pursuit network and is modulated by attention and working memory (Wild and Treue, 2021); its absence is consistent with timed motion processing being offline, although it is absence of evidence rather than a demonstrated deactivation.

## Sleep Deprivation and Timing Drift

What happens when recalibration is withheld? A single night without sleep produces a large increase in visual tracking variability (Figure 3), with tasks requiring continuous motion prediction affected more than simple reaction-time tasks (Heaton et al., 2014; Tong et al., 2014). Across neuroimaging studies of attention, acute sleep loss reduces activation in the frontoparietal attention network and increases thalamic activation (Ma et al., 2015). This profile suggests that sleep loss disproportionately impairs predictive timing rather than producing only generalized slowing.

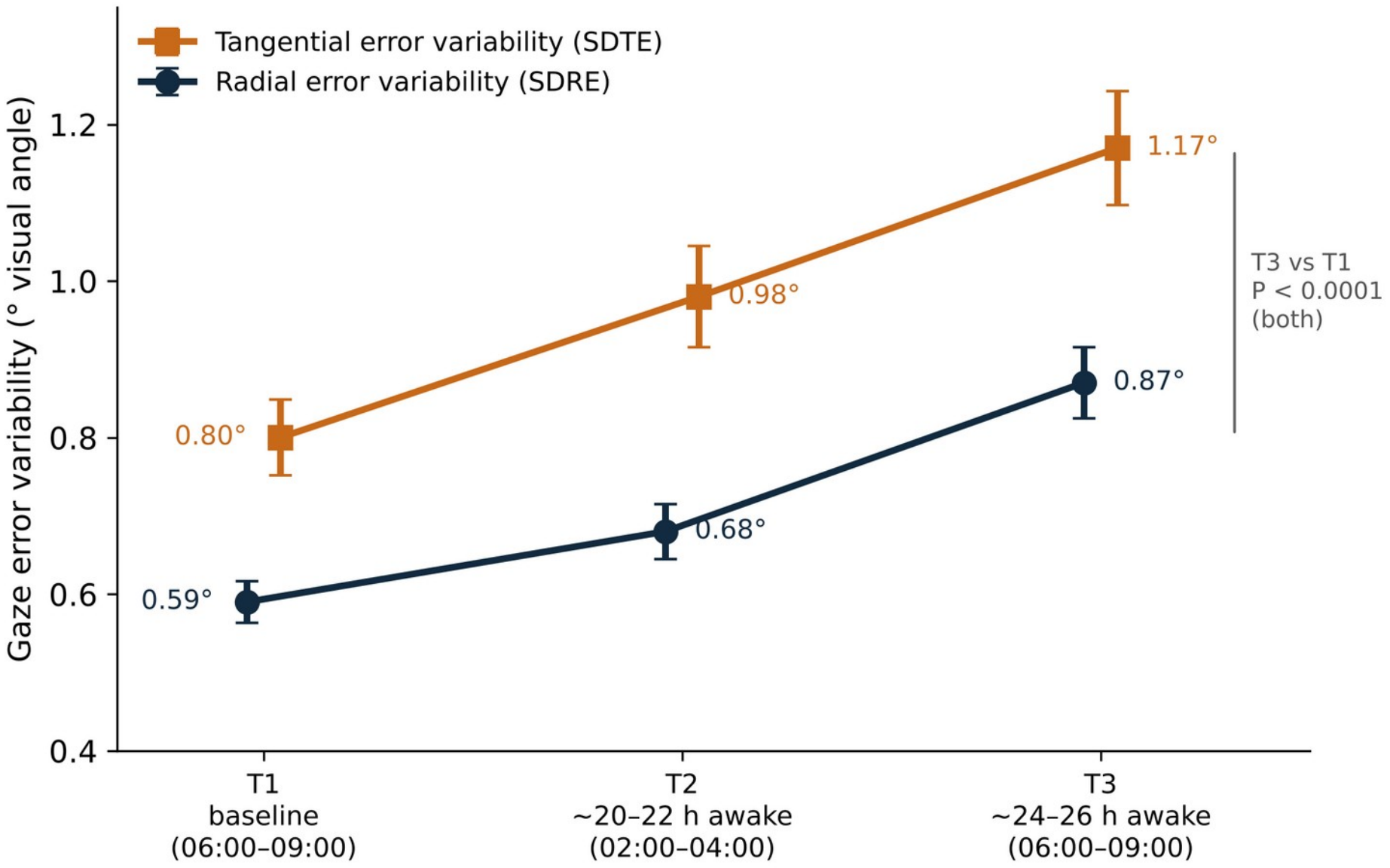

**Figure 3.** Visual tracking variability across one night of sleep deprivation. Mean radial (SDRE) and tangential (SDTE) gaze error variability during circular visual tracking at baseline (T1, 06:00–09:00), after about 20–22 h awake (T2, 02:00–04:00) and after about 24–26 h awake (T3, 06:00–09:00) in 87 military personnel. Error bars, ±1 SEM computed from the reported standard deviations. Both measures increased across the night (T3 vs T1, $P < 0.0001$). Drawn from the summary statistics in Table II of Heaton et al. (2014).

On this view, increased tracking variability after sleep deprivation is the behavioral expression of accumulated timing drift in the visual sensorimotor loop. The claim is mechanistic and testable: disrupting phasic REM should preferentially degrade tasks that depend on collicular–cerebellar prediction, especially predictive visual tracking and oculomotor timing. Synaptic homeostasis accounts propose that sleep renormalizes synaptic strength built up during waking (Tononi and Cirelli, 2006, 2014); the present hypothesis concerns a different variable, the phase coherence of a timing loop, which could drift even when synaptic weights are restored.

Recovery-sleep studies qualify this claim. A scoping review of 31 studies of recovery sleep after total sleep deprivation or sleep restriction in healthy adults found that total sleep time was the most important factor for cognitive recovery, with slow-wave activity and sleep microstructure as candidate explanations of individual differences; REM sleep was not among the main factors reported (Beauchamps et al., 2026). The cognitive outcomes were mainly sustained attention and memory rather than predictive visual tracking, and most associations were group-level, so the REM-specific prediction above remains untested rather than refuted.

Clinical data give indirect support. In patients with moderate-to-severe obstructive sleep apnea, those whose respiratory events occurred mainly during REM sleep (13 of 74) were slower on the Trail Making Test (parts A and B) and more impulsive than patients whose events occurred mainly during non-REM sleep, despite lower overall apnea severity (Fernandes et al., 2026). The sample was small, and intermittent hypoxia and arousals are confounds, so the finding links REM-concentrated sleep disruption to slower visuomotor attention without isolating phasic REM.

## An Asymmetric-U Across the Lifespan

Intra-individual variability in sensorimotor timing provides a measurable index of the integrity of the timing scaffold. Variability in choice reaction time follows a U-shaped course across the lifespan, high in childhood, lowest in young adulthood and rising gradually with age (Williams et al., 2005; Figure 4).

Oculomotor variability shows the same asymmetric-U in two datasets. In visual tracking (Maruta et al., 2017), 143 people aged 7–82 showed steep improvement in tracking variability from childhood to a minimum between about 20 and 50 years, followed by gradual decline; smooth-pursuit gain followed a parallel inverted U (Figure 5). In a saccade reaction test (Maruta and Ghajar, 2026), 169 people aged 8–82 showed the fastest saccade initiation (6.5 per second; median latency 154 ms) at 22.5 years and the least variable initiation at 25.7 years; arrival speed peaked at 22.0 years (5.2 per second; median latency 194 ms), with variability lowest at 31.4 years (Figure 6).

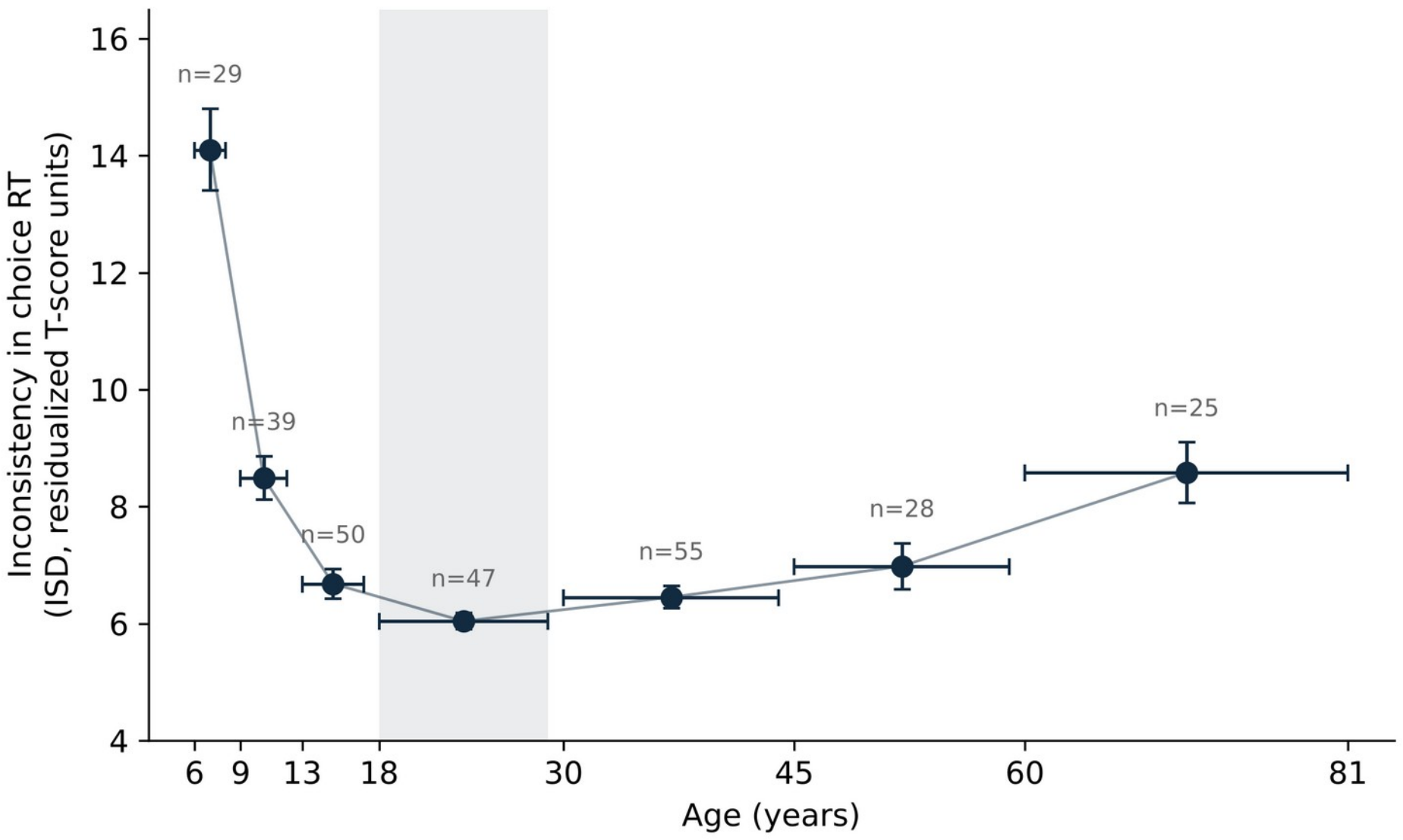

**Figure 4.** Inconsistency in choice reaction time across the lifespan. Intra-individual standard deviation (ISD) of residualized choice reaction time in seven age groups (n = 273, ages 6–81 years). Points are plotted at group mid-age; horizontal bars show each age range and vertical bars ±1 SEM computed from the reported standard deviations; shading marks young adulthood (18–29 years), the minimum. Variability falls steeply through childhood and adolescence and rises gradually in later life. Drawn from Table 1 of Williams et al. (2005).

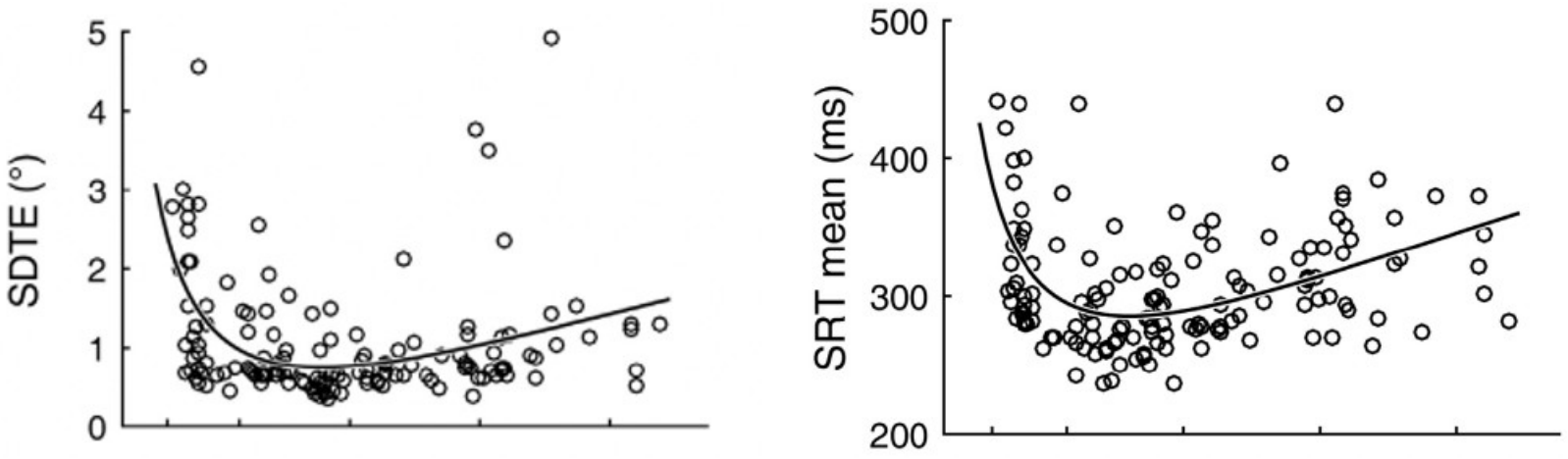

**Figure 5.** Visual tracking and simple reaction time across the lifespan (Maruta et al., 2017; n = 143, ages 7–82). Tangential error variability (SDTE, left) is lowest between about 20 and 50 years; simple reaction time (right) follows a broadly similar course. Horizontal axis: age (years), 7–82. Panels reproduced, cropped, from Maruta et al. (2017), Front. Neurol. 8:640, CC BY 4.0.

Together these datasets indicate that oculomotor timing precision improves steeply through childhood and adolescence, peaks in young adulthood and declines gradually thereafter. The trajectory is consistent with maturation and later degradation of cerebellar timing, though longitudinal and physiological confirmation is still needed.

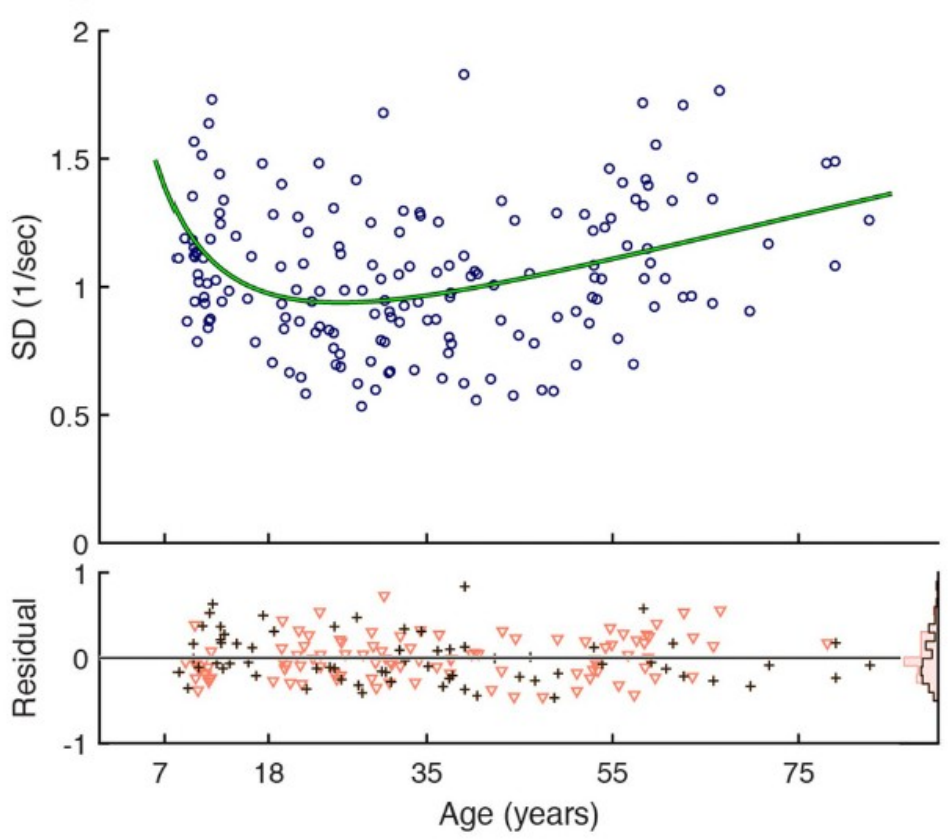

**Figure 6.** Saccade reaction across the lifespan (Maruta and Ghajar, 2026; n = 169, ages 8–82). Variability of saccade initiation speed is lowest from the mid-20s to the early 30s. Reproduced from Maruta and Ghajar (2026), Front. Neurol. 17:1739645.

The same trajectory parallels the course of REM sleep. REM sleep is the dominant brain state of the fetus; at birth it occupies about eight hours a day, comparable to waking and non-REM sleep, and it declines to about two hours in adults (Roffwarg et al., 1966; Blumberg et al., 2020). This early predominance inspired the ontogenetic hypothesis that REM sleep serves a uniquely important function for the developing brain (Roffwarg et al., 1966). REM sleep is most abundant in the young of altricial mammals and birds, which are born relatively immature, a pattern any functional theory must explain (Blumberg et al., 2020). The twitches of active sleep provide a developing animal with self-generated sensorimotor feedback (Blumberg et al., 2013). REM proportion then declines to adult levels and falls further with age (Robbins and Quan, 2024).

Phasic REM events also decline with aging. Rapid-eye-movement density is reduced in healthy older adults, mainly through lower eye-movement incidence (Darchia et al., 2003); phasic events change with age and sex (Wauquier, 1993); and very old people show shorter bursts and fewer sustained burst sequences (Vegni et al., 2001). Cerebellar aging may compound the decline. Stereology shows no uniform global loss of granule or Purkinje cells with age, but a selective loss of both in the anterior lobe (Andersen et al., 2003), and cerebellar aging follows nonlinear molecular trajectories (Ma et al., 2026). The model therefore predicts a double deficit in older adults, weaker phasic-REM coupling and reduced cerebellar plasticity, that together reduce nightly resynchronization and increase timing variability.

Recent data link this decline to neurodegenerative pathology. In two independent cohorts of older adults, aging was associated with a shift of REM delta activity from fast sawtooth waves toward slow, non-REM-like delta waves, particularly during phasic REM; the shift was associated with amyloid-β and tau burden and with poorer overnight memory retention independent of non-REM sleep quality, and APOE variation was associated with lower sawtooth-wave density (Desel et al., 2026). The outcome measured was memory, not timing, so the finding supports phasic REM as a vulnerable, age- and pathology-sensitive substrate without testing the predicted rise in timing variability.

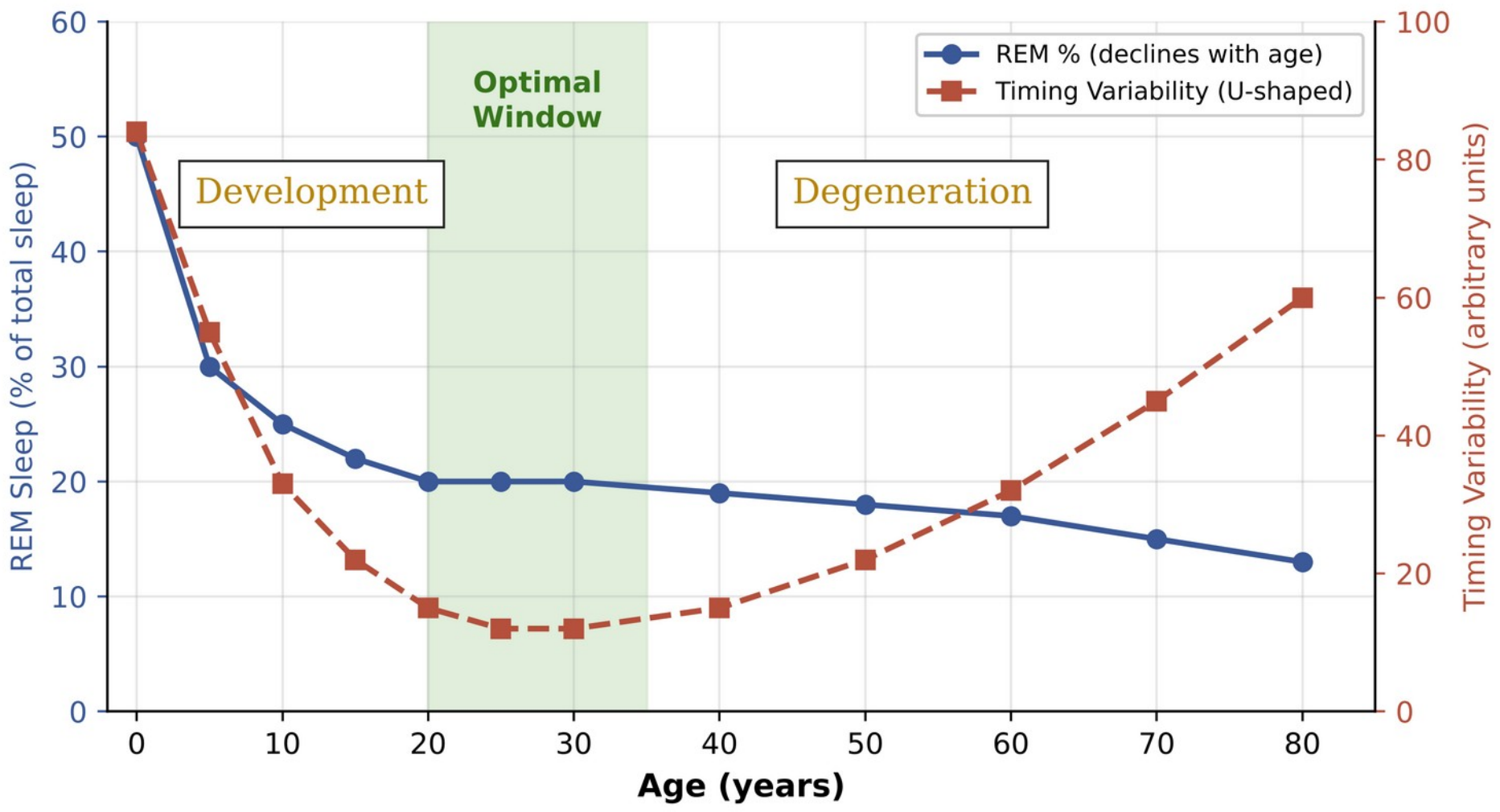

**Figure 7.** Parallel lifespan trajectories, schematic. REM sleep as a percentage of total sleep declines with age while timing variability follows a U-shaped course; the shaded band marks the young-adult interval of lowest variability. The curves are a conceptual model, not plotted data.

The REM Reset framework accounts for the correspondence in three phases. In early development, high REM density may provide intensive coupling for a developing granule-cell scaffold. Umzeit I proposed that play from birth to puberty builds the granule-cell connectivity on which predictive timing depends; the present hypothesis adds that REM sleep recalibrates that connectivity each night while it is being built. In young adulthood, the scaffold is mature and adequately maintained by adult levels of phasic REM, producing peak precision. In aging, declining phasic REM and cerebellar aging weaken nightly resynchronization, and timing variability rises, reducing attentional performance.

## What Is REM Sleep Across Species?

Comparative evidence divides species by their reliance on vision. In animals that depend on vision to move through the world, REM sleep activates visual cortical areas. In animals that depend on other senses, REM sleep is absent or confined: echolocating dolphins and whales show no unequivocal REM sleep, and the electroreceptive platypus shows REM components in the brainstem without cortical activation. This is why the present hypothesis is stated for a specific visual sensorimotor circuit rather than for REM sleep as a whole.

The pressure to enter REM sleep can be intense. Sleep deprivation in mammals and birds is followed by rebound, and horses, which can stand in non-REM sleep but must lie down for REM sleep, may enter REM sleep while standing when they are reluctant to lie down, with sudden loss of muscle tone and injurious falls (Blumberg et al., 2020). Birds, by contrast, can remain standing in either sleep state, even on one foot, and early descriptions of avian REM sleep were difficult to publish because the episodes were brief and lacked complete atonia, failing a template drawn from adult mammals (Blumberg et al., 2020).

Birds, which rely heavily on vision, show the visual pattern. Functional MRI of naturally sleeping pigeons shows that REM sleep, relative to non-REM sleep, activates primary and higher-order visual areas of the pallium, including regions that process optic flow during flight (Ungurean et al., 2023). The activation extends to the tectofugal thalamic relay, nucleus rotundus, including its subdivision that responds to looming objects; to pontomesencephalic reticular structures reaching the deep layers of the optic tectum; to cerebellar folia II–VI, part of the oculomotor cerebellum that integrates optic flow and local motion; and to cerebellar nuclei that receive optic-flow mossy-fiber input from the nucleus of the basal optic root (Ungurean et al., 2023). The lateral geniculate, the thalamic station of PGO waves in mammals, was not activated. The authors speculate that the pigeons may have dreamed of flying (Ungurean et al., 2023). Avian REM episodes are short, typically under 10 s, but occur hundreds of times a night (Ungurean et al., 2023), and, as in mammals, the proportion and duration of REM sleep increase toward the end of the night (Yeganegi and Ondracek, 2023).

For REM Reset, the avian pattern is notable because the activated network centres on the optic tectum, the avian homologue of the superior colliculus, and on the visual-motion territory of the cerebellum: a tecto-cerebellar circuit comparable to the Reset circuit, engaged in an animal whose flight depends on precise visual timing. Dreaming of flight is the authors’ inference from the activation pattern, not a report. The findings are consistent with the hypothesis but do not test it.

Monotremes show the components of REM sleep in an unusual combination. The sleeping platypus shows rapid eye movements and twitches of the head and bill, yet its cortex shows the slow waves typical of non-REM sleep (Siegel et al., 1999; Blumberg et al., 2020). The platypus forages underwater at night and locates prey with electroreceptors in its bill (Scheich et al., 1986). Measured by twitching, the platypus has more REM sleep than any other animal studied, about eight hours a day; measured by cortical activation, it has very little (Siegel et al., 1999). One interpretation is that REM sleep generated in the brainstem preceded REM sleep with cortical activation in mammalian evolution (Siegel, 2022). Ostriches, members of the most basal living group of birds, show a similar combination, with REM-sleep features occurring alongside slow-wave cortical activity, suggesting that the separation of REM and non-REM sleep followed a recurring sequence in the independent evolution of the two states in mammals and birds (Lesku et al., 2011).

For REM Reset, these cases separate the brainstem and cerebellar components of REM sleep (eye movements, twitches, PGO-related activity) from cortical activation. The hypothesis locates the calibrating operation in the brainstem–cerebellar loop, which is present in monotremes and basal birds even when cortical activation is not. This is a proposal to be tested, not an established conclusion.

The most striking exception comes from cetaceans. Dolphins and whales show no unequivocal REM sleep; they sleep unihemispherically, one hemisphere sleeping while the other remains vigilant, and lack the bilateral state of PGO waves, atonia and rapid eye movements (Lyamin et al., 2008). Three features may explain the exception within the present framework: cetaceans navigate largely by echolocation rather than vision, reducing the need for precise visual timing calibration; continuous swimming precludes the bilateral atonia that safe REM sleep requires; and they may use alternative calibration mechanisms suited to echolocation. Semi-aquatic mammals such as seals show intermediate patterns: on land they display bilateral REM sleep, whereas in water they shift to unihemispheric sleep with little REM sleep (Lyamin et al., 2008). This environmental modulation suggests that REM sleep is dispensable when visual timing demands are reduced, a prediction tested by the comparative questions in Questions for Future Investigation.

## How Does REM Reset Differ from Other Theories of REM Function?

Many functions have been proposed for REM sleep, and few have been eliminated; some theories address the whole state, others single components, and others the complementary roles of REM and non-REM sleep (Blumberg et al., 2020). Three contemporary accounts are closest to the present one.

Classical memory-consolidation theories propose that REM sleep strengthens or reorganizes memory traces through replay and synaptic remodeling. The REM Refining and Rescuing hypothesis treats REM sleep as a signal-to-noise operation: it refines learning-specific nodes within a memory representation and rescues or normalizes weaker representations, through cortical and hippocampal mechanisms (Shuster et al., 2025). REM Reset is complementary but distinct. Both require repeated non-REM–REM cycles, selective REM microstates and phasic events. Refining and Rescuing concerns representational content, which neurons in a memory network remain salient; REM Reset concerns temporal precision, whether the timing scaffold that binds perception and action remains phase-coherent. The two operations are dissociable: a memory could be sharpened while the timing scaffold remains drifted, and timing precision could be restored without improving a particular memory. A decisive experiment would measure both at once. Refining and Rescuing predicts changes in memory tuning and peak normalization; REM Reset predicts changes in cerebellar coherence, motor thalamic firing near 9–10 Hz and timing precision below 100 ms.

A third contemporary account assigns a different function to the same phasic events. The ring, resonance and renormalization (RRR) framework proposes that spontaneous sleep events, including sawtooth and ponto-geniculo-occipital (PGO) waves during REM sleep, transiently activate (“ring”) ever-changing sets of circuits, probe how readily subnetworks are engaged and re-engaged (“resonance”), and drive synaptic renormalization that protects synapses that resonate well and down-selects the rest; in this selectionist view, sleep does not instruct circuits what to store but selects the activation patterns that resonate best (Tononi and Cirelli, 2026). RRR and REM Reset both give PGO-related phasic activity a functional role, but RRR concerns which synapses are retained, whereas REM Reset concerns whether a closed tecto-ponto-cerebello-tectal loop restores the timing precision of the granule-cell scaffold. Under RRR, PGO-rich sleep should be followed by selective synaptic down-selection; under REM Reset, by reduced next-day timing variability linked to cerebellar phase coherence during phasic REM.

The defensive activation theory proposes that REM sleep protects visual cortex from takeover by other senses during the visual deprivation of sleep (Eagleman and Vaughn, 2021). It shares with REM Reset the premise that visual cortex is actively driven during REM and that PGO-related activity matters, but the two differ in what is maintained and in the predicted consequences of disruption. First, defensive activation is a theory of cortical territory; REM Reset is a theory of temporal prediction in a closed visual sensorimotor circuit. Second, defensive activation does not require a strong distinction between phasic and tonic REM; REM Reset does, because PGO bursts provide the coupling signal and reduced climbing-fiber activity provides the protected window, so selective phasic REM disruption should impair timing more than equivalent tonic REM disruption. Third, defensive activation is visual and cortical; REM Reset is visual and oculomotor but subcortical and cerebellar, and motor-cortical activation in phasic REM remains compatible with it as a downstream readout (De Carli et al., 2016). Fourth, REM persists long after early critical periods and declines gradually with aging, in parallel with timing variability, a course more naturally linked to lifelong timing maintenance than to cortical takeover alone. Fifth, cetaceans lack unequivocal REM sleep and sleep unihemispherically, but they are not fully visually deprived during sleep and rely heavily on echolocation; REM Reset predicts that species with different sensorimotor timing demands use different calibration strategies (see What Is REM Sleep Across Species?). Defensive activation may correctly identify one consequence of REM-related visual activation. REM Reset assigns the upstream operation to the closed collicular–cerebellar loop and interprets visual cortical activation as the downstream expression of a recalibrated timing circuit.

## Questions for Future Investigation

Answers to the following questions would test the framework proposed here.

### Molecular and cellular level

- Do granule cells in oculomotor cerebellar territories show greater phase coherence during phasic REM than during tonic REM or non-REM sleep?
- Does disrupting Golgi-cell coupling, or gap-junction-mediated synchronization, impair the recovery of timing precision after sleep?
- Are climbing-fiber complex spikes reduced during phasic REM relative to waking and tonic REM?

### Circuit level

- Does collicular mossy-fiber input through the pontine nuclei and NRTP phase-lock to PGO-related or REM-saccade-related phasic events?
- Does Golgi-cell firing track granule-cell desynchronization and predict recovery of coherence in the collicular–cerebellar loop?
- Does experimental activation of climbing fibers during phasic REM disrupt loop recalibration and impair next-day visual timing?
- Do the colliculus, pontine relays, cerebellar cortex and deep nuclei show increased coherence during phasic REM, with deep-nuclear output returning to the colliculus?

- Do motor thalamic firing near 9–10 Hz and cortical alpha dynamics covary with collicular–cerebellar coherence, as downstream readouts?
- Do later phasic REM episodes in a night show stronger loop coherence than earlier ones?

### Behavioral level

- Does selective phasic REM deprivation impair predictive visual tracking, saccade adaptation and visual interval timing more than duration-matched tonic REM disruption?
- Does morning oculomotor timing precision correlate with the previous night’s phasic REM density and with collicular–cerebellar coherence during phasic REM?
- Do flash-lag magnitude and visual tracking variability increase with sustained wakefulness and recover in proportion to subsequent phasic REM?
- Is trial-to-trial inconsistency in choice reaction time (Williams et al., 2005) reduced more after a nap containing phasic REM than after a duration-matched non-REM nap, in proportion to phasic REM density?

### Development

- Do infants or adults with REM sleep disorders show delayed development or impairment of visual-oculomotor timing precision?
- Does the fall in visual timing variability from childhood to young adulthood track the maturation of collicular–cerebellar pathways and granule-cell synchronization?
- Does REM density in childhood interact with play, the daytime builder of granule-cell connectivity proposed in Umzeit I, in predicting timing precision after puberty?

### Comparative level

- Do species with higher phasic REM density and greater visual-oculomotor timing demands show lower visual timing variability, after controlling for brain size and sensory ecology?
- Do semi-aquatic mammals tested after periods of reduced bilateral REM show reduced visual timing precision compared with periods of normal bilateral REM?

### Clinical level

- Do interventions that increase phasic REM or enhance collicular–cerebellar coherence improve visual timing precision in older adults?
- Do patients with traumatic brain injury and REM abnormalities show disproportionate deficits in visual tracking, saccade timing and oculomotor prediction?
- Do patients with REM sleep behavior disorder show timing deficits that correlate with disruption of REM architecture?

## Summary

Sleep is often said to restore; the question is what, and how. It is postulated here that phasic REM sleep recalibrates a closed tecto-ponto-cerebello-tectal circuit that supports accurate temporal prediction in vision. The loop runs from the superior colliculus through pontine relays and the NRTP to cerebellar granule-cell and Purkinje networks, and from the deep nuclei back to the colliculus. During phasic REM, coherent collicular and PGO-related mossy-fiber drive, together with silenced climbing fibers, allows the granule-cell population to resynchronize partially without erasing learned timing. This assigns REM sleep a specific role in restoring the timing precision that the predictive brain state framework identified as the substrate of attention.

**What is well established:** the anatomy of the collicular–pontine–cerebellar–collicular loop; reduced complex-spike and increased simple-spike activity in REM sleep; the distinct physiology of phasic and tonic REM; increased visual tracking variability after sleep deprivation; the U-shaped lifespan course of timing variability and the decline of REM sleep and phasic REM density with age; and the time-locking of cerebellar nuclear output to synchronized Purkinje input.

**What is interpretive:** that phasic REM functions as a protected recalibration window; that the granule-cell population behaves as a Kuramoto-like oscillator ensemble driven above threshold by PGO activity; that the cerebellar microcircuit implements a neuronal phase-locked loop; that thalamic firing and cortical alpha index the recalibrated loop; and that the progressive continuity of dreams across the night reflects accumulating resynchronization. These are proposals to be tested, not settled findings.

The strongest version of the hypothesis requires state-resolved testing: simultaneous measurement of phasic REM events, collicular activity, pontine relays, granule-cell and Purkinje coherence, deep-nuclear output, and next-day visual tracking or oculomotor precision. The decisive prediction is that phasic REM improves visual temporal prediction and continuity by restoring coherence in this closed circuit.

As Schopenhauer intuited, sleep may wind the clock. REM Reset specifies a candidate clockwork, a recurrent visual timing loop linking the superior colliculus and the cerebellum, whose nightly recalibration lets visual snapshots, eye movements and their predicted consequences be experienced as continuous in waking life.

***Sleep is to a man what winding up is to a clock.***

## Acknowledgments

The author thanks the Brain Trauma Foundation and Defense Health research funding for the studies that support this hypothesis.

## Author Contributions

J.G. conceived the hypothesis, developed the framework, prepared the figures and wrote the manuscript. Use of AI: Claude (Anthropic), an AI assistant, was used under the author’s direction for literature searching, verification of citations against PubMed, drafting and editing of text, reference formatting, and preparation of figures. The author reviewed, revised and approved all content and takes full responsibility for the manuscript. The AI tool is not an author.

## Funding

The author received no specific funding for this work.

## Conflict of Interest

The author is a shareholder in NeuroSync. The author declares no other competing interests.

## Data and Code Availability

This is a hypothesis and synthesis article; no new data were generated. Figures 4 to 6 reproduce or adapt published data from the cited sources.